%% file: bare_jrnl_new_sample4.tex
\documentclass[lettersize,journal]{IEEEtran}
\usepackage[ruled,linesnumbered]{algorithm2e}
\usepackage{cite}
\usepackage{amsmath,amssymb,amsfonts}
\usepackage{algorithmic}
\usepackage{array}
\usepackage[caption=false,font=normalsize,labelfont=sf,textfont=sf]{subfig}
\usepackage{textcomp}
\usepackage{stfloats}
\usepackage{url}
\usepackage{verbatim}
\usepackage{graphicx}
\usepackage{longtable}
\usepackage{makecell}
\usepackage{url}
\usepackage{hyperref}

\usepackage{booktabs} 
\usepackage{multirow} 
\usepackage{tcolorbox}
\usepackage{colortbl}
\usepackage{xcolor}
\usepackage{stfloats}

\definecolor{hzcolor}{RGB}{10, 186, 181}

\newcommand{\rqbox}[1]{\begin{tcolorbox}[left=5pt,right=5pt,top=5pt,bottom=5pt,colback=gray!5,colframe=gray!40!black,before skip=6pt,after skip=6pt]#1\end{tcolorbox}}

\begin{document}

\title{ProbeFuse: Probing-Guided Fusion of Functional Modules from Code Pre-Trained Models for Classification Tasks}

\author{
\begin{center}
\begin{minipage}[t]{0.33\linewidth}
\centering
Yu Zhao\\
Nanjing University of Aeronautics and Astronautics\\
Nanjing, China\\
zhao\_yu@nuaa.edu.cn
\end{minipage}%
\hfill
\begin{minipage}[t]{0.33\linewidth}
\centering
Lina Gong*\\
Nanjing University of Aeronautics and Astronautics\\
Nanjing, China\\
gonglina@nuaa.edu.cn
\end{minipage}%
\hfill
\begin{minipage}[t]{0.33\linewidth}
\centering
Zhiqiu Huang*\\
Nanjing University of Aeronautics and Astronautics\\
Nanjing, China\\
zqhuang@nuaa.edu.cn
\end{minipage}

\vspace{1em}

\begin{minipage}[t]{0.33\linewidth}
\centering
Jian Xie\\
Nanjing University of Aeronautics and Astronautics\\
Nanjing, China\\
xiejian\_5@nuaa.edu.cn
\end{minipage}%
\hfill
\begin{minipage}[t]{0.33\linewidth}
\centering
Haoyu Gao\\
The University of Melbourne\\
Melbourne, Australia\\
haoyug1@student.unimelb.edu.au
\end{minipage}%
\hfill
\begin{minipage}[t]{0.33\linewidth}
\centering
Christoph Treude\\
Singapore Management University\\
Singapore\\
ctreude@smu.edu.sg
\end{minipage}
\end{center}
}

\markboth{Journal of \LaTeX\ Class Files,~Vol.~14, No.~8, August~2021}%
{Shell \MakeLowercase{\textit{et al.}}: A Sample Article Using IEEEtran.cls for IEEE Journals}

\IEEEoverridecommandlockouts
\IEEEpubid{0000--0000/00\$00.00~\copyright~2021 IEEE}

\maketitle

\begin{abstract}
Software engineering (SE) classification tasks play important roles in software development and maintenance. Recent exploratory studies have found that using only part layers can achieve performance comparable to the complete model and different layers of code PTMs capture distinct types of code knowledge, e.g., syntactic and structural information, which triggers our thinking: Is it possible to achieve comparable performance simply by retaining these layers containing the information and recombining them?  Therefore, we first conduct a preliminary study to analyze the impact of fusing multiple functional modules from code PTMs on code classification tasks. The result shows that code PTMs can outperform their full model by retaining only lexical, syntactic, and structural modules and fusing functional modules from different code PTMs has the potential to combine the advantages of different PTMs, improving the performance while reducing hardware resource consumption during actual deployment. However, we also found that different module combinations lead to different performance. Therefore, a new challenge is how to find and fuse the most beneficial code modules from multiple code PTMs. In order to address this issue, we further propose ProbeFuse, a probing-guided fusion framework of functional modules from code PTMs for classification tasks. ProbeFuse first uses probing technology to detect each layer of code PTMs and divide them into sets of lexical modules, syntactic modules, and structural modules. Then, ProbeFuse uses genetic algorithm (GA) to search and fuse a suitable number of complementary code functional modules from the candidate sets to form a new PTM and apply it to downstream classification tasks. We conduct experiments for effectiveness using six different code PTMs on two different SE classification tasks with three performance metrics and four greenness metrics. The results show that ProbeFuse can achieve better performance than all the original full PTMs with higher efficiency and fewer hardware resources. We encourage SE practitioners to use our ProbeFuse method in practice to fully utilize the complementary advantages of multiple code PTMs in the pool according to task requirements to easily create new intelligent code PTMs to achieve performance and greenness improvements.
\end{abstract}


\input{01-Introduction}

\input{02-Related-works}
\input{03-Experimental_data}

\input{04-Preliminary_study}

\input{05-Proposed_method}

\input{06-Experimental_validation}

\input{07-Discussions}
\input{08-Conclusion}

\section*{Acknowledgments}
This research is funded by the National Natural Science Foundation of China under grant No. U2241216, the Shenzhen Science and Technology Program under grant No. JCYJ20240813152507009 and the Basic and Applied Basic Research Foundation of Guangdong Province under grant No. 2026A1515010518, the Foundation of the Key Laboratory of Safety-Critical Software (Nanjing University of Aeronautics and Astronautics), the Collaborative Innovation Center of Novel Software Technology and Industrialization and the High Performance Computing Platform of Nanjing University of Aeronautics and Astronautics.

\bibliographystyle{IEEEtran}
\bibliography{IEEEabrv,mybibliography}

\end{document}

%% file: 01-Introduction.tex
\section{Introduction}\label{sec:introduction}
\IEEEPARstart{S}{oftware} engineering downstream classification tasks have always been an important research topic in the field \cite{DBLP:journals/tse/WanXHLYY20, DBLP:conf/wcre/RoyC18}. Improving the performance of such tasks can not only enhance the efficiency of software development and maintenance but also provide strong support for software quality assurance and automated software engineering. For example, technical debt detection \cite{DBLP:journals/tse/YuXCYW25, DBLP:conf/iwpc/YonekuraK0FI25} focuses on discovering potential problems in code that affect maintainability and long-term evolution quality, thereby helping developers identify and eliminate technical debt promptly. Benefiting from strong capability in code representation learning, code PTMs have been widely adopted to achieve better performance compared to traditional methods in multiple downstream classification tasks \cite{DBLP:conf/issta/ZengTZLZZ22, DBLP:journals/tnn/NiuLNL24, DBLP:journals/ese/JiangCHSM24, DBLP:journals/corr/abs-2501-13742}.

\IEEEpubidadjcol Due to differences in network architectures, pre-training objectives, and training corpora, different code PTMs exhibit distinct representation capabilities \cite{DBLP:conf/kbse/ZhaoGHWW024, DBLP:journals/tnn/NiuLNL24}. In past application practices, SE researchers and practitioners typically use the entire code PTMs as the smallest search unit, choosing a suitable one from the candidate pool for fine-tuning or further design.  Recent studies \cite{DBLP:conf/kbse/ZhaoGHJW25} have explored two code PTMs fusion and demonstrated performance gains over individuals. However, simple ways of choosing one suitable code PTM or fusing two code PTMs cannot effectively utilize the relevant syntactic and semantic knowledge in code PTMs.

Recent exploratory studies \cite{DBLP:conf/kbse/KarmakarR21, DBLP:journals/tse/KarmakarR24} on code PTMs have revealed that different layers of the same code PTM capture distinct types of code knowledge, including lexical, syntactic, structural, and semantic information. More importantly, prior work \cite{DBLP:conf/sigsoft/GrishinaHM23} has shown that representations extracted from part layers can achieve performance comparable to that of the complete model on classification tasks. This finding inspires us: Is it possible to achieve comparable performance simply by retaining the layers containing the information and recombining them? 

Motivated by this, we pose the following research question: Can modular fusion of code PTMs improve the performance of code classification tasks? To our knowledge, no research has systematically explored and verified this question. Therefore, we first conduct a preliminary study to compare modular fusion models with original full code PTMs on code classification tasks, aiming to evaluate the feasibility and effectiveness of modular fusion. Specifically, we conducted experiments using six different PTMs (including BERT \cite{DBLP:conf/naacl/DevlinCLT19}, CodeBERT \cite{DBLP:conf/emnlp/FengGTDFGS0LJZ20}, StarEncoder \cite{DBLP:journals/tmlr/LiAZMKMMALCLZZW23}, CodeGPT \cite{DBLP:conf/nips/LuGRHSBCDJTLZSZ21}, PolyCoder \cite{DBLP:conf/pldi/Xu0NH22} and CodeGen \cite{DBLP:conf/iclr/NijkampPHTWZSX23})  on code clone detection and technical debt detection tasks under the within PTM scenario, cross PTMs scenario and cross architectures scenario. We found that code PTMs can outperform their full model by retaining only lexical, syntactic, and structural modules and fusing functional modules from different code PTMs has the potential to combine the advantages of different PTMs, improving the performance of classification tasks while reducing hardware resource consumption during actual deployment. However, we also found that different module combinations lead to different performance levels. Another problem arises: How to find and fuse the most beneficial code modules from multiple PTMs? 

Based on this, this paper further proposes ProbeFuse, a probing-guided fusion framework of functional modules from code PTMs for SE classification tasks. The framework consists of two stages: (1) code PTM modularization and (2) code module search and fusion. Specifically, we first use probing techniques to divide code PTMs into sets of lexical modules, syntactic modules, and structural modules. Then, we use GA to search for and fuse an appropriate set of functional modules, thereby constructing a new model that fully exploits complementary knowledge from different models.

We evaluate ProbeFuse using the same six code PTMs on the two SE classification tasks. The results show that the proposed ProbeFuse can achieve better F1-Score, AUC-PR and MCC and higher efficiency than the original full model fusion method with higher efficiency, fewer hardware resources and lower test latency. Furthermore, we discuss ProbeFuse in more depth to demonstrate its necessity, the advantages of its two key components, and the relationship between ProbeFuse and the layer reuse method Coding-Fuse and existing code PTM distillation methods. 

This paper provides guidance for future SE researchers and practitioners, that is, they can try using ProbeFuse to fuse code modules to generate new code PTMs, thereby obtaining novel models that could balance performance and greenness with different parameter scales and complementary semantic knowledge, so as to fully combine and utilize the advantages of various code PTMs in the open source repository to improve performance, efficiency and resource utilization.

In summary, the main contributions of this paper are as follows:
\begin{itemize}
    \item We systematically investigate the impact of fusing code functional modules from the same code PTMs, different PTMs and different architectures compared with the original full code PTM on the SE classification tasks.
    \item We propose ProbeFuse, a probing-guided fusion framework of functional modules from code PTMs for SE classification tasks that can modularize code PTMs and search and fuse code modules into a new model to combine the strengths of individuals.
    \item We demonstrate the effectiveness of the proposed method ProbeFuse in terms of performance and greenness, and discuss the efficiency in SE practice.
    \item We make our code and data publicly available in the open-source repository to promote community research and practice at \href{https://github.com/SEOpenLab/TSE}{https://github.com/SEOpenLab/TSE}.
\end{itemize}

\textbf{Paper Organization.} For the remainder of this paper, Section \ref{sec:related_works} discusses the related works. Section \ref{sec:study_design} presents candidate code PTMs, code-related classification tasks and datasets used in our study. Section \ref{sec:preliminary_study} provides the approach and results for the modular fusion code PTMs of the preliminary study. Section \ref{sec:proposed_method} provides the details of the proposed ProbeFuse. Section \ref{sec:experimental_validation} evaluates the proposed method ProbeFuse in effectiveness and efficiency. Section \ref{sec:discussion} discusses the best functional modules fusion methods and current code PTM distillation methods, as well as the validity threats. Finally, Section \ref{sec:conclusions} concludes the paper.

%% file: 02-Related-works.tex
\section{Related Work}\label{sec:related_works} 
This section introduces related work from two aspects. The first focuses on the application ways of code PTMs to code-related classification tasks, and the second examines the exploration for the knowledge learned in code PTMs.

\subsection{Code PTMs application ways}
Many SE researchers are considering how to better utilize the code PTMs when solving code-related classification tasks. The most common approach is to select a suitable complete one from the code PTMs pool for fine-tuning or redesigning according to the task \cite{BLP:conf/icse/Le25}. Besides this practice, Shi et al. \cite{DBLP:conf/issta/ShiW0DH0023} proposed a resource-efficient, fast training method Telly that freezes some layers and fine-tunes only other layers and could achieve comparable performance with training complete model. have attempted to reduce the parameters of code PTMs using methods such as distillation and pruning to achieve performance close to that of the full model on SE classification tasks. Shi et al. \cite{DBLP:conf/kbse/Shi0XK022, DBLP:conf/icse/Shi0KXH024} proposed Compressor and Avatar, both genetic algorithm-based model distillation methods applied to CodeBERT and GraphCodeBERT that can compress into extremely small models with negligible performance loss. Building on this, Liu et al. \cite{DBLP:journals/ase/LiuLBWYSZ26} proposed a novel knowledge distillation technique called PIONEER, primarily aimed at improving the robustness of the model while distilling code PTMs. SAAD et al. \cite{DBLP:journals/pacmse/SaadLCVS25} proposed Alpine, which is an adaptive programming language-independent pruning technique. Recent researchers have introduced the concept of ensemble learning. Zhao et al. \cite{DBLP:conf/kbse/ZhaoGHJW25} proposed the Coding-Fuse method by locating and fusing the optimal potential early layers of two different code PTMs to improve SE classification performance and reduce resource consumption. However, the aforementioned ways of using code PTMs can only utilize the capabilities of one code PTM and the fusion methods are based on the perspective of machine learning classification tasks, failing to effectively leverage the advantages and the code attribute information of multiple code PTMs. 

\subsection{Code PTMs exploration}
Many SE researchers conducted detailed explorations of code PTMs to decipher their mechanisms of understanding code and what specific code knowledge they learn. Karmakar et al. \cite{DBLP:conf/kbse/KarmakarR21, DBLP:journals/tse/KarmakarR24 } are the first to explore code PTMs using probing techniques and probing tasks. They defined a probing framework comprising 15 probing tasks and analyzed the understanding of surface, syntactic, structural, and semantic features of source code by multiple code PTMs. Similar exploratory works include Wan et al. \cite{DBLP:conf/icse/WanZZSXJ22} and Ma et al. \cite{DBLP:journals/tosem/MaLZXWHZL24}. The former analyzed code PTMs from three perspectives: attention mechanisms, word vectors, and syntax tree induction, while the latter specifically analyzed the ability of code PTMs to learn code syntactics and semantics. In addition, researchers also explored each layer of code PTMs. Shi et al. \cite{DBLP:conf/issta/ShiW0DH0023} delved into the code information of each layer of code PTMs, finding that pre-trained representations and their code knowledge are consistently preserved during fine-tuning according to the lexical, syntactic, structural, and semantic attributes of the source code. Grishina et al. \cite{DBLP:conf/sigsoft/GrishinaHM23} empirically studied 12 strategies for creating composite representations of early layers, and found that they could obtain comparable performance with only 3 out of 12 layers of CodeBERT. These explorations of code PTMs inspire us to consider whether it is possible to effectively utilize the knowledge of multiple code PTMs in the PTM pool by retaining modules containing code attribute information and recombining them.

\subsection{Model reassembly in computer vision}
Researchers in computer vision were among the first to investigate the reassembly and composition of pretrained models. Yang et al. \cite{DBLP:conf/nips/YangZLYW22} proposed DeRy, which employs a cover set optimization strategy to jointly decompose multiple pretrained networks and group functionally equivalent network modules. Based on this, DeRy further combines integer programming with training-free performance estimation to optimize the task performance of reassembled models while satisfying hardware resource constraints. Pan et al. \cite{DBLP:conf/cvpr/HePL0Z24} proposed SN-Net, which introduces lightweight stitching layers between modules from different pretrained networks to construct networks with varying computational costs and predictive performance, thereby accommodating diverse deployment resource requirements. To address the limitations of fixed Vision Transformer (ViT) architectures in adapting to the computational constraints of different deployment environments, Lin et al. \cite{DBLP:conf/nips/LinZCYW024} proposed a Learngene-based model decomposition and reassembly approach, which is inspired by polynomial decomposition and decomposes ViTs into a set of learnable basic components, termed Learngenes, and recombines these components to construct pre-initialized ViT models of different scales, enabling flexible adaptation of model architectures to deployment resource requirements. However, such existing methods primarily target general-purpose vision models and tasks, making them difficult to directly apply to code PTMs. On the one hand, different code PTMs may employ different vocabularies and code representation mechanisms, increasing the difficulty of ensuring compatibility and composition across model modules. On the other hand, existing methods do not explicitly account for the distribution of code-related knowledge, such as lexical, syntactic, and structural attributes, within code PTMs when designing module partitioning and fusion mechanisms. ProbeFuse addresses this gap by organizing and selecting internal modules of code PTMs based on code attributes and jointly searching for module combinations and connectors using a genetic algorithm. 

%% file: 03-Experimental_data.tex
\begin{table}[t]
  \centering
  \setlength{\tabcolsep}{1.8pt}   
   \fontsize{7.9}{8.4}\selectfont
  \caption{Six candidate code pre-trained models with different architectures.}
  \label{tab:ptms}
  \begin{tabular}{ccccp{3.5cm}}
    \toprule
    PTM Name  &Architecture& Size  & Dimension & Pre-training Corpus \\
    \midrule
   BERT &Encoder&110M&768&3300M pure English text from BooksCorpus and Wikipedia\\
   CodeBERT &Encoder&125M&768&8.5M datapoints across 6 PL from Github repositories\\   
   StarEncoder &Encoder&125M&768&86 PL from GitHub issues and Git commits\\
   CodeGPT &Decoder&124M&768&1.1M Python and 1.6M Java functions from CodeSearchNet  \\    
   PolyCoder &Decoder&160M&768&249 GB of code across 12 PL from GitHub \\ 
   CodeGen &Decoder&350M&1024&1812 GB of NL and PL from ThePile, BigQuery, BigPython\\ 

  \bottomrule
\end{tabular}
\end{table}

\section{Experimental Data}\label{sec:study_design}
In this section, we provide detailed descriptions of six candidate code PTMs and two SE classification tasks and datasets. 

\subsection{Candidate code PTMs}
To ensure the comprehensiveness of the experiments in this study, we examine six different code PTMs (three PTMs for each architecture) with different backgrounds, i.e., the pre-training corpus should be diversified, so as to allow modular recombination with different advantages. Details can be seen in Table \ref{tab:ptms}, we select BERT \cite{DBLP:conf/naacl/DevlinCLT19}, CodeBERT \cite{DBLP:conf/emnlp/FengGTDFGS0LJZ20}, StarEncoder \cite{DBLP:journals/tmlr/LiAZMKMMALCLZZW23}, CodeGPT \cite{DBLP:conf/nips/LuGRHSBCDJTLZSZ21}, PolyCoder \cite{DBLP:conf/pldi/Xu0NH22} and CodeGen \cite{DBLP:conf/iclr/NijkampPHTWZSX23}. Note that 1) Although BERT is not a code PTM, we would choose it because recent exploratory studies \cite{DBLP:conf/kbse/KarmakarR21, DBLP:journals/tse/KarmakarR24} have shown BERT could be a benchmark for program comprehension, and recent reasearch also exhibits good performance for SE classification tasks \cite{DBLP:journals/spe/AhmedPHLHGBC24, DBLP:conf/apsec/ZengZG24, DBLP:conf/kbse/ZhaoGHJW25}, 2) We choose popular encoder-only, decoder-only and exclude encoder-decoder architectures since code PTMs with encoder-only and decoder-only are more widely adopted in SE field  \cite{DBLP:journals/tnn/NiuLNL24, DBLP:conf/icse/NiuLNCGL23}.

\subsection{SE classification tasks and datasets}
We choose two SE classification tasks, code clone detection and technical debt detection to proceed with the experiment. 

Code clone detection is a critical task in software engineering, aiming to identify identical or highly similar code snippets in a source code repository. This task is widely used in scenarios like code deduplication, plagiarism detection, and software maintenance. For this task, we conduct experiments on the widely recognized BigCloneBench dataset \cite{DBLP:conf/icsm/SvajlenkoIKRM14}, which contains four different types of code clones \cite{DBLP:conf/wcre/WangLM0J20} with more than 1 million samples. Technical debt detection is another critical task in software engineering, aiming to identify, measure, and manage the debt incurred during software development by sacrificing long-term quality for short-term speed. For this task, we use the dataset shared by Maldonado et al. \cite{DBLP:journals/tse/MaldonadoST17, DBLP:conf/internetware/LiuYCZ22} with more than 30,000 samples, whose source code comments were extracted from GitHub to detect self-admitted technical debt like design debts and requirement debts. Such a large-scale dataset and different types of classification tasks are designed to ensure the stability of the conclusions and to generalize them to a wider range of fields.

\begin{table}[t]
  \centering
   \scriptsize
  \setlength{\tabcolsep}{1.2pt}     
  \caption{Statistics of the two classification tasks datasets.}
  \label{tab:dataset}
  \begin{tabular}{cccc}
    \toprule
    Tasks Name  &Examples  & Token Length Distribution & Train/Valid/Test\\
    \midrule
   Code Clone Detection &1731860&78\%$\le$400, 22\%$>$400 & 901028/415416/415416\\
   Technical Debt Detection &38360&94\%$\le$200, 6\%$>$200 & 23012/7674/7674\\

  \bottomrule
\end{tabular}
\end{table}

When experimenting on these two classification tasks, in order to ensure fairness, we divide the dataset into training set, validation set and test set in the same proportion as previous studies \cite{DBLP:conf/nips/LuGRHSBCDJTLZSZ21,DBLP:conf/kbse/ZhaoGHJW25}. We also control the input information to be the same, that is, the length of the input code of the code clone detection task and technical debt detection are controlled at 400 tokens and 200 tokens, respectively. As shown in Table \ref{tab:dataset}, this is enough to cover most of the samples in the dataset, ensuring the amount of data information while avoiding the influence of too many padding tokens on the experimental results \cite{DBLP:conf/emnlp/NagarajanR23, DBLP:conf/nips/LinGGLSX0Y0DC24, toker-etal-2025-padding}, ensuring the adequacy of the experimental results.

%% file: 04-Preliminary_study.tex
\section{Empirical Study}\label{sec:preliminary_study}
In this section, we construct a preliminary empirical study to explore the impact of modular fusion of code PTMs on SE classification tasks to verify the feasibility and potential of modular fusion of code PTMs. Next, we will first introduce the modular code PTMs method, and then we propose two RQs for analysis.
\subsection{Modular Code PTM}
The key to modular code PTMs lies in dividing each into functionally distinct modules and the overall into multiple sets of functionally similar modules. Prior probing studies have shown that lexical, syntactic, and structural knowledge are predominantly encoded in different focal layers, respectively, while semantic knowledge is distributed across the entire model and preserved before and after fine-tuning \cite{DBLP:conf/kbse/KarmakarR21, DBLP:journals/tse/KarmakarR24, DBLP:conf/issta/ShiW0DH0023}. Inspired by these findings, we realized that for code language, lexical, syntactic, and structural information can serve as explicit criteria to differentiate code PTMs by layer, and the probing technology can be used to partition modules by layer. 

Specifically, to identify functionally distinct modules, we employ three probing tasks: Identifier Tagging (IDN), AST Node Tagging (AST), and Cyclomatic Complexity Prediction (CPX), which correspond to lexical, syntactic, and structural knowledge, respectively. Specifically, IDN evaluates the ability of each layer of the code PTM to distinguish different identifier types and thus serves as a proxy for lexical knowledge. AST assesses the capability of capturing abstract syntax tree information, which reflects syntactic knowledge. CPX measures the ability to model code complexity and control-flow structures, making it suitable for probing structural knowledge.

We employ the same experimental procedure as Karmakar et al. \cite{DBLP:conf/kbse/KarmakarR21}, using a subdataset of 1000 Java samples with a uniform class distribution (split ratio of 6:2:2) from the JEMMA dataset for probing, which are different from the task datasets shown in Table \ref{tab:dataset} to avoid data leakage during application. Specifically, for code PTMs, we freeze its parameters and add a simple linear probing classifier to the output of each layer of the code PTM. Next, we train and evaluate the probing classifier on the three tasks mentioned above, calculating the accuracy on the test set for each probing task. The layer with the highest accuracy is considered to have the richest probing information.

Finally, for the three probing tasks of each code PTM, we use a sliding window strategy to calculate the sum of the accuracy of consecutive layers of length 2, and return the result with the highest score. That is, each module consists of two consecutive layers with the highest accuracy. Following the above process, each code PTM is divided into three modules: the two consecutive layers with the richest lexical information constitute the lexical module, the two consecutive layers with the richest syntactic information constitute the syntactic module, and the two consecutive layers with the richest structural information constitute the structural module. Since semantic knowledge has been shown to be distributed throughout the entire model rather than concentrated in specific layers \cite{DBLP:conf/issta/ShiW0DH0023}, it is implicitly preserved within all selected modules.

\begin{table}[t]
\centering
  \caption{Results of modular six code pre-trained models.}
  \label{tab:modular}
  \setlength{\tabcolsep}{2.5pt}     
\begin{tabular}{cccc}
\toprule
\multicolumn{1}{c}{\textbf{PTM Name}} & \multicolumn{1}{c}{\textbf{Lexical Module}} & \multicolumn{1}{c}{\textbf{Syntactic Module}} & \multicolumn{1}{c}{\textbf{Structural Module}} \\
\midrule
BERT                                  & 1 layer-2 layer                           & 11 layer–12 layer                             & 7 layer–8 layer                                \\
CodeBERT                              & 5 layer–6 layer                             & 1 layer–2 layer                               & 3 layer–4 layer                                \\
StarEncoder                           & 3 layer–4 layer                             & 8 layer–9 layer                               & 5 layer–6 layer                                \\
CodeGPT                               & 8 layer–9 layer                             & 1 layer–2 layer                               & 4 layer–5 layer                                \\
PolyCoder                             & 9 layer–10 layer                            & 3 layer–4 layer                               & 11 layer–12 layer                              \\
CodeGen                               & 11 layer–12 layer                           & 1 layer–2 layer                               & 7 layer–8 layer                               \\
\bottomrule
\end{tabular}
\end{table}

\subsection{Result Analysis}
The results of modular code PTMs, which are obtained following the steps of the aforementioned probe-guided modular approach are as shown in Table \ref{tab:modular}. Next, we explore the impact of modular fusion of code PTMs in three scenarios: within the same PTM, across PTMs, and across architectures, to verify the feasibility and potential. Specifically, we design the following two RQs to proceed.

\textbf{RQ1: How about the impact of fusing code modules from the same PTMs on SE downstream classification tasks compared to the original full PTMs?}

\textbf{Approach:} 
To answer this question, we evaluate six code PTMs on the two classification tasks and systematically compare the performance and hardware of code modules fusion from the same PTMs with original full code PTMs. Specifically, for the original full code PTMs applied to the tasks, we follow the design pipeline \cite{DBLP:conf/nips/LuGRHSBCDJTLZSZ21}, where a fully connected classifier is attached to the code PTMs output and all parameters are fine-tuned. For code modules fusion from the same PTMs, we use the same above design pipeline, the difference is that only the lexical, syntactic, and structural modules extracted from the same PTM are retained and directly connected according to their original layer order. For training, all models are trained for at most 100 epochs with early stopping based on the validation F1-score. Training terminates if the validation F1-score does not improve for 10 consecutive epochs, and the checkpoint with the best validation performance is selected for testing. In order to conduct a thorough evaluation, for the performance evaluation, we evaluate the F1-Score, AUC-PR and MCC \cite{DBLP:conf/euromicro/CarpioA20, DBLP:journals/csur/YangXLG22, DBLP:conf/ease/GrayBD0C11a, DBLP:conf/icml/DavisG06, DBLP:journals/tsmc/TangZCK09} on the test dataset, combining the three can make a more comprehensive evaluation of the performance. For the hardware evaluation \cite{10.1145/3708525}, we evaluate the GPU memory occupied during training, while considering the final storage consumption of the model, which can achieve exhaustive evaluations of hardware resources in actual deployment \cite{DBLP:journals/ipm/YangZZCLCZC26}.

\textbf{Results:} Table \ref{tab:rq2} presents the comparison results of two classification tasks based on the original six different full code PTMs and the fused code modules from the same code PTM (referred as Modular Fusion Within PTM). Among them, the bold values indicate that Modular Fusion Within PTM is better than the corresponding, and no special style values indicate that Modular Fusion Within PTM is worse than the corresponding.

\textbf{Observation 1) Code PTMs are able to outperform the complete model by retaining only the lexical, syntactic, and structural modules and require less GPU and storage resources in both code clone detection and technical debt detection tasks.} As shown in Table \ref{tab:rq2}, for the code clone detection task, compared with the corresponding original full PTMs, the modular fusion comes from the same PTM achieves better F1-Score F1-Score, AUC-PR and MCC values in three cases out of six. In another three cases, modular fusion within CodeGPT, CodeGen, and PolyCoder does not outperform the corresponding three full PTMs. Even so, their performance gap is at most 1.9\% of PolyCoder's MCC. For the technical debt detection task, the results are similar. In addition, it can also be seen that compared with the original full PTMs, the GPU resources required for finetuning all parameters and the final model storage space occupied by modular fusion from the same code PTM are less than those of the corresponding original single PTMs for all the experiments in the six cases, and the maximum hardware resource savings exceeded 50\%. One possible explanation for this phenomenon is that some layers in the full model contribute redundant or task-irrelevant representations. Removing these layers is equivalent to an implicit regularizer, which could reduce model capacity and improve performance. This means that for a code PTM applied to a specific classification task, good performance and greenness could be achieved by simply aggregating the most informative lexical, syntactic, and structural modules, which showcase the potential of modular fusion.

\rqbox{\textbf{Summary.} 
Code PTMs can outperform their full model by retaining only lexical, syntactic, and structural modules while requiring fewer GPU and storage resources for both code clone detection and technical debt detection.}

\begin{table*}[!ht]
\centering
\setlength{\tabcolsep}{4.5pt}     
\caption{Comparison results of multiple performance and hardware evaluation metrics of the original full PTMs and the modular fusion within PTM, cross the PTM, and cross the architecture on the code clone detection and technical debt detection tasks. $\uparrow$ indicates metrics the larger the better.}
  \label{tab:rq2}
\begin{tabular}{ccccccc|ccccc}
\toprule
 \multirow{2}{*}{Settings} & Tasks  & \multicolumn{5}{c}{Code clone detection} & \multicolumn{5}{c}{Technical debt detection}  \\
 & Metrics&F1-Score$\uparrow$& AUC-PR$\uparrow$& MCC$\uparrow$ & \makecell{Storage\\(MB)$\downarrow$} & \makecell{GPU\\(MB)$\downarrow$} & F1-Score$\uparrow$& AUC-PR$\uparrow$ & MCC$\uparrow$ & \makecell{Storage\\(MB)$\downarrow$} & \makecell{GPU\\(MB)$\downarrow$} \\
\midrule                                       
\multirow{6}{*}{\makecell{Original \\ Full PTM}} 
& BERT        & 0.865   & 0.875   & 0.844      &418  &16603     & 0.828   & 0.843  & 0.816  &414  &2561                          \\
& CodeBERT    & 0.931   & 0.935   & 0.920      &481  &17015     & 0.846   & 0.853  & 0.831  &476  &2875                         \\
& StarEncoder & 0.915   & 0.920   & 0.902      &479  &17013     & 0.852   & 0.861  & 0.839  &474  &2881                         \\
& CodeGPT     & 0.933   & 0.937   & 0.922      &485  &23575     & 0.817   & 0.833  & 0.805  &480  &3369                          \\
& PolyCoder   & 0.940   & 0.944   & 0.930      &525  &14491     & 0.829   & 0.840  & 0.815  &520  &2971                         \\
& CodeGen     & 0.917   & 0.923   & 0.904      &1220 &42594    & 0.831   & 0.841  & 0.816   &1210 &6611                         \\

    \midrule                                        
\multirow{6}{*}{\makecell{Modular Fusion \\ Within PTM}}    
& BERT      & \textbf{0.913}  & \textbf{0.918}  & \textbf{0.899}    &\textbf{256} &\textbf{9271}    & \textbf{0.845} & \textbf{0.852} & \textbf{0.830}  &\textbf{251} &\textbf{1789}             \\
& CodeBERT & \textbf{0.937}   & \textbf{0.940}  & \textbf{0.927}    &\textbf{318} &\textbf{8945}     & 0.843 & 0.850 & 0.828 &\textbf{314} &\textbf{2161}             \\
& StarEncoder & \textbf{0.930}   & \textbf{0.935}  & \textbf{0.919} &\textbf{317} &\textbf{8943}     & \textbf{0.856} & \textbf{0.862} & \textbf{0.842} &\textbf{312} &\textbf{2149}             \\
& CodeGPT     & 0.929 & 0.935 & 0.918    &\textbf{323} &\textbf{12743}     & \textbf{0.824} & 0.832 & \textbf{0.807} &\textbf{318} &\textbf{2351}             \\
& PolyCoder & 0.924   & 0.930   & 0.912  &\textbf{339} &\textbf{7817}     & 0.777 & 0.795 & 0.761 &\textbf{334} &\textbf{2151}               \\
& CodeGen    & 0.910    & 0.915  & 0.896 &\textbf{521} &\textbf{14169}     & 0.821 & 0.832 & 0.805 &\textbf{513} &\textbf{3127}            \\

    \midrule                                        
\multirow{6}{*}{\makecell{ Modular Fusion \\ Cross PTM}}    
& BERT-CodeBERT    & \textit{0.902}  & \textit{0.907}  & \textit{0.886}      &\textbf{268} &\textbf{9305}  & \textit{0.842} & \textit{0.852} & \textit{0.828}   &\textbf{264} &\textbf{1807}            \\
& BERT-StarEncoder & \textit{0.910}   & \textit{0.915}  & \textit{0.896}     &\textbf{269} &\textbf{9305}    & \textit{0.836} & \textit{0.843} & \textit{0.820}    &\textbf{265} &\textbf{1827}          \\
& CodeBERT-StarEncoder & \textbf{0.937}   & \textbf{0.940}  & \textbf{0.927}  &\textbf{331} &\textbf{9493}    & \textit{0.847} & \textit{0.858} & \textit{0.834}    &\textbf{327} &\textbf{2181}          \\
& CodeGPT-CodeGen   & \textit{0.931} & \textit{0.935} & \textit{0.920}        &\textbf{391} &\textbf{13691} & \textbf{0.844} & \textbf{0.852} & \textbf{0.829}    &\textbf{386} &\textbf{2743}          \\
& CodeGPT-PolyCoder & 0.927   & 0.931   & 0.915                               &\textbf{339} &\textbf{10703} & \textbf{0.833} & \textbf{0.844} & \textbf{0.819}     &\textbf{334} &\textbf{2283}           \\
& CodeGen-PolyCoder  & \textit{0.928}    & \textit{0.933}  & \textit{0.917}   &\textbf{492} &\textbf{12009}    & 0.828 & 0.838 & 0.813          &\textbf{487} &\textbf{2887}   \\
    \midrule  
\multirow{9}{*}{\makecell{Modular Fusion \\ Cross Architecture}}    
& BERT-CodeGPT   & \textit{0.921}  & \textit{0.926}  & \textit{0.909}    &\textbf{267} &\textbf{10725}    & \textbf{0.845} & \textbf{0.854} & \textbf{0.831}     &\textbf{263} &\textbf{1909}          \\
& BERT-CodeGen & \textit{0.884}   & \textit{0.891}  & \textit{0.867}    &\textbf{324} &\textbf{11537}     & \textbf{0.846} & \textbf{0.857} & \textbf{0.833}      &\textbf{319} &\textbf{2135}        \\
& BERT-PolyCoder & \textit{0.913}   & \textit{0.918}  & \textit{0.899}  &\textbf{272} &\textbf{8687}    & \textbf{0.836} & \textbf{0.847} & \textbf{0.822}     &\textbf{268} &\textbf{1823}         \\
& CodeBERT-CodeGPT   & 0.925 & 0.929 & 0.913   &\textbf{329} &\textbf{10939}      & \textit{0.842} & \textbf{0.854} & \textit{0.830}             &\textbf{325} &\textbf{2203} \\
& CodeBERT-CodeGen & \textbf{0.934}   & \textbf{0.938}   & \textbf{0.923}  &\textbf{387} &\textbf{11999}     & \textbf{0.848} & \textbf{0.854} & \textbf{0.833}     &\textbf{382} &\textbf{2429}           \\
& CodeBERT-PolyCoder   & \textbf{0.942}    & \textbf{0.945}  & \textbf{0.932} &\textbf{334} &\textbf{9135}      & \textit{0.843} & \textit{0.852} & \textit{0.829}           &\textbf{330} &\textbf{2157}  \\
& StarEncoder-CodeGPT   & \textbf{0.946}    & \textbf{0.950}  & \textbf{0.938} &\textbf{327} &\textbf{10935}      & \textbf{0.856} & \textbf{0.863} & \textbf{0.842}      &\textbf{323} &\textbf{2189}       \\
& StarEncoder-CodeGen   & 0.891    & 0.898  & 0.875   &\textbf{385} &\textbf{12027}    & \textbf{0.855} & \textbf{0.861} & \textbf{0.841}          &\textbf{380} &\textbf{2429}   \\
& StarEncoder-PolyCoder  & \textit{0.936}    & \textit{0.939}  & \textit{0.926}  &\textbf{332} &\textbf{9133}     & \textit{0.842} & \textit{0.851} & \textit{0.828}            &\textbf{328} &\textbf{2163} \\

    \bottomrule                                 
\end{tabular}
\vspace{-0.4cm}
\end{table*}

\textbf{RQ2: How about the impact of fusing code modules from the different PTMs on SE downstream classification tasks compared to the original full PTMs?}

\textbf{Approach:} 
To address this RQ, we conduct experiments to systematically compare the performance and hardware of code module fusion from the different PTMs and architectures with the original full code PTMs on the two classification tasks. Due to the numerous possible module combinations, we evaluate a limited number of experiments. Specifically, for cross-PTM fusion, we sequentially replace the structural modules of two different PTMs to achieve module fusion. In detail, for the three encoder architectures BERT, CodeBERT, and StarEncoder, we replace the structural module from BERT with structural modules from CodeBERT and StarEncoder, respectively, and then replace the structural module from CodeBERT with a structural module from StarEncoder and the same approach was taken for the three decoder code PTMs and finally resulting in six fusion models. For module fusion across different architectures, we sequentially replace the structural modules of the encoder architecture PTM with structural modules from the decoder architecture. For example, for the encoder architecture BERT, we sequentially replace the structural module from BERT with structural modules from CodeGPT, CodeGen, and PolyCoder. The same approach was taken for CodeBERT and StarEncoder and ultimately yields nine fusion models across different architectures. Since the fused modules originate from different PTMs, a three-layer fully connected network is introduced to connect feature representations. Finally, we adopt the same training pipeline, training strategy, and evaluation metrics as those used in RQ1 to ensure a fair comparison.

\textbf{Results:} Table \ref{tab:rq2} shows the comparison results of two classification tasks based on the original six different full code PTMs and the fused code modules from the different code PTMs and architectures (referred as Modular Fusion Cross PTM/Architecture). Among them, the bold values indicate that Modular Fusion is better than the corresponding two, the italic values indicate that Modular Fusion falls between the corresponding two, and no special style values indicate Modular Fusion is worse than the corresponding two.

\textbf{Observation 2) The Modular Fusion Cross PTMs and Cross Architecture both have the potential to improve the limitations of F1-Score, AUC-PR and MCC of the code clone detection and technical debt detection tasks compared with the corresponding two original code PTMs with fewer GPU and Storage resources. }  As shown in Table \ref{tab:rq2}, for modular fusion from different code PTMs and same architectures, there is one case, i.e., CodeBERT-StarEncoder, for which F1-Score, AUC-PR and MCC are better than the original CodeBERT and StarEncoder on the code clone detection task. There are two cases, i.e., CodeGPT-CodeGen and CodeGPT-PolyCoder, which are better than the original two PTMs on the technical debt detection task.  Similar results can also be found in modular fusion cross architectures scenario. For the code clone detection task, the modular fusion cross architectures achieve better F1-Score, AUC-PR and MCC values three times in nine cases. And the technical debt detection task occurs six times in nine cases.  In addition, in these cases, the GPU resources required and the final model storage space occupied are less than those of the corresponding original PTMs. These results show that code PTMs from different PTMs and architectures can also be integrated and demonstrate great potential.

\textbf{Observation 3) Different functional module combinations result in various performance levels. } As shown in Table \ref{tab:rq2}, for the code clone detection task, there are eight cases out of twenty-one where the performance of the code functional modular fusion falls between the original two PTMs and seven cases out of twenty-one where the performance is better than the original two PTMs. For the technical debt detection task, there are six cases falling between and eleven cases better. This means that most combinations of code functional modules fusion will outperform the original two full PTMs (43\% in our experiments), next is falling somewhere between the original full PTMs (33\% in our experiments), and only a very small probability of causing performance degradation (24\% in our experiments). Nevertheless, the functional modular fusion still holds great potential. As can be seen, in the code clone detection task, the fusion of StarEncoder and CodeGPT achieves the highest F1-score (0.946), AUC-PR (0.950), and MCC (0.938), outperforming all the original full PTMs. Moreover, this is not an isolated case. Similar results are observed for the fusion of CodeBERT and PolyCoder, which also surpasses all the original full PTMs. A consistent trend can also be observed in the technical debt detection task, where the StarEncoder–CodeGPT fusion and functional module fusion from StarEncoder achieves better performance than all the original full PTMs. These results indicate that different code functional modules learn highly complementary knowledge and representation patterns. By selectively combining these modules, modular fusion can exploit representation diversity and complementary knowledge more effectively than relying solely on larger model scales. As a result, the fused new model preserves the strengths of the original models while reducing parameter redundancy, which not only provides an effective means of breaking the performance ceiling of software engineering classification tasks but also offers a resource-efficient solution that reduces hardware requirements.

\rqbox{\textbf{Summary.} 
The code modular fusion has the potential to exceed the performance limitations and significantly reduce the hardware consumption compared with the original full PTMs, but different functional module combinations may lead to various performance levels.}

%% file: 05-Proposed_method.tex

\section{ProbeFuse: Probing-Guided Fusion of Functional Modules from Code Pre-Trained Models for Classification Tasks}\label{sec:proposed_method}

\begin{figure*}[!ht]
  \centering
\includegraphics[width=1\linewidth]{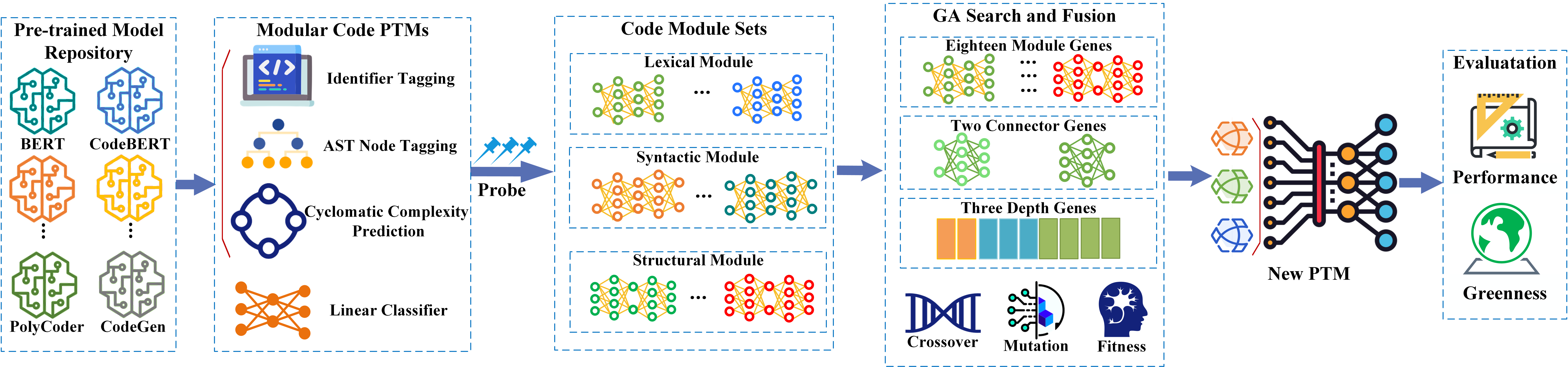}
  \caption{The framework of the proposed ProbeFuse.}
\label{fig:framework}
\vspace{-0.4cm}
\end{figure*}

Previous results demonstrate the potential of fusing functional modules from code PTMs. However, different module combinations lead to different performance levels. Therefore, a new challenge is finding and fusing code modules with the best potential performance. To address this issue, this paper proposes ProbeFuse, a probing-guided fusion framework of functional modules from code PTMs for SE classification tasks. As shown in Figure \ref{fig:framework}, the core of this framework is quite simple, consisting of two steps: modular code PTMs and code module search and fusion. The modular code PTMs have already been introduced in Section \ref{sec:preliminary_study}, so next we introduce the details of code module search and fusion based on genetic algorithms.

\subsection{Problem Formulation}
We formulate the modular code PTM fusion process as a neural architecture search problem. This involves automatically searching for the optimal fusion of multiple code functional modules. 

Formally, the search space consists of four components: code functional modules, connectors, depth and search objective. The code functional modules set can be represented as: $\mathcal{M} = \{M_1,M_2,M_3,...,M_k\}$, which includes six code PTMs with eighteen modules (see Section \ref{sec:preliminary_study}). Module-level search enables finer-grained structural combinations, offering greater structural flexibility and search efficiency compared to existing model-level search. The connectors set can be represented as: $\mathcal{C} = \{C_1,C_2\}$, where $C_1$ represents a three-layer linear connector (LC), and $C_2$ represents a three-layer linear network with gating mechanism (GLC). Connectors are employed to feature mapping and facilitate information transfer between adjacent modules since modules originating from different code PTMs may learn representations in different latent spaces. The depth set can be represented as: $\mathcal{D} = \{2,3,4\}$, which represents the number of modules included in a fusion architecture. Since each functional module corresponds to two consecutive layers of an original Code PTM, limiting the fusion depth effectively controls both the search cost and the final model size, while maintaining sufficient expressive power. Finally, the search objective can be represented as: $\mathcal{P} = Max\_P\{M,C,D\}$. Through combinations of modules, connectors, and lengths, the ultimate goal is to find the module combination setting that performs best.

\subsection{GA search and fusion}
The problem definition reveals that there are more than 20,000 possible module combinations. Evaluating each possible candidate module combination through training and testing is clearly computationally infeasible. Therefore, we propose a genetic algorithm-based strategy to guide the code module search and fusion process. Algorithm \ref{algorithm:GA} outlines the working principle of GA, which first initializes the population (line 1), then executes crossover and probabilistic mutation to generate children (lines 2-13), further calculates the fitness function and retains chromosomes with better fitness (line 14). Finally, returns the elitist chromosome with the highest fitness value (lines 16-17).

\begin{algorithm}[!ht]
  \fontsize{9}{9}\selectfont
  \caption{GA-guided search and fusion} 
  \label{algorithm:GA}
  \SetAlgoLined
  {$M$: code modules, $C$: connectors, $D$: depth, \\
    $max\_iter$: maximum iterations, $P_m$: mutation probability}
  {$chromosome$: [$D, M, C$]}
  $population$ = random\_initialization($chromosomes$)\;
  \While{not exceed $max\_iter$}{
    {}
    $new\_pop = []$ \;
    \While{$len(new\_pop) < pop\_size$}{
        $child$ = crossover($population$) \;
        $p = random(0,1)$ \;
        \eIf{$p < P_m$}{
        $child$ = mutation($population$)\;
        }{
          $child$ = $child$\;
        }
        $new\_pop$.append($child$)\;
    }
    $population$ = selection($population \cup new\_pop$)\;
  }
  $chromosome$ = argmax(population); \\
  \algorithmicreturn{ $chromosome$}
\end{algorithm}

\textbf{Genes.} Genes are the smallest decision-making units in the genetic algorithm. Our algorithm has three types of genes, i.e., 18 code functional module genes, 2 connection layer genes, and 3 depth genes, which are consistent with the problem definition.

\textbf{Chromosomes.} In the genetic algorithm, a chromosome represents a candidate solution to the objective and consists of a set of genes. In our study, this represents a complete trainable model structure. For example, a chromosome could be $\{3,M_1,M_5,M_9,C_1,C_1\}$, representing a candidate model composed of three modules: Module1, Module3, and Module5, with feature mapping between modules via linear connector. Following common GA practices, we initialize a set of chromosomes by randomly setting values within them. These randomly initialized chromosomes (i.e., the population) provide seeds for evolutionary iterations.

\textbf{Fitness.} In the genetic algorithm, the fitness function measures and compares the quality of chromosomes in the population. A higher fitness indicates that the chromosome is closer to the target. Clearly, the search target in the problem definition is our fitness function. In our study, we use the F1-Score on the validation set as the fitness function during the search process, i.e., $Fitness = Max\_F1\{M,C,D\}$, and employ a lightweight training strategy for fast evaluation. That is, for each model composed of module combinations represented by a chromosome, if the F1-Score on the validation set does not increase for one consecutive round, the chromosome is saved.

\textbf{Operations.} In each iteration, we use two standard genetic operators, crossover and mutation, to generate new chromosome structures. Specifically, we employ a single-point crossover strategy. Given two parent chromosomes, a crossover position is randomly selected to exchange the module and connector sequences, thereby generating a new offspring. For mutation, a point mutation strategy is performed with probability $P_m$, where a module or connector from one chromosome is randomly selected and replaced with another candidate from the search space, the mutation probability is 0.3 for both module and connector mutations in the experiments. After generating a new generation in one iteration, an elitist retention strategy is used to maintain search stability and discard chromosomes with low fitness values, with tournament selection size 3 and 2 elites. Finally, the chromosome with the highest fitness is selected from the population as the final fusion model.

After GA identifies the optimal module combination, the training process for the final checkpoint is the same as that of RQ1, i.e., trained for up to 100 epochs, and training stops after 10 consecutive epochs without validation F1 improvement, and the best checkpoint is used for testing, which ensures the adequacy of training and fairness in comparing performance and efficiency.

%% file: 06-Experimental_validation.tex
\begin{table*}[!ht]
\centering
  \caption{Comparison results of multiple performance and greenness evaluation metrics of ProbeFuse and original full PTMs on the code clone detection and technical debt detection tasks. $\uparrow$ indicates the larger the better.}
  \label{tab:rq3}
\begin{tabular}{lccccc|cccc}
  \toprule
  \multirow{3}{*}{Tasks}&\multirow{3}{*}{Settings}    & Evaluation   & \multicolumn{3}{c}{Performance evaluation} & \multicolumn{4}{c}{Greenness evaluation}    \\  && Metrics    & F1-Score$\uparrow$  & AUC-PR$\uparrow$  & MCC$\uparrow$   & \makecell{GPU\\(MB)$\downarrow$}  & \makecell{Throughput\\ (example/s)$\uparrow$} & \makecell{Latency\\(s)$\downarrow$}   & \makecell{Storage\\(MB)$\downarrow$}      \\
    \midrule                                    
 \multirow{7}{*}{\makecell{Code\\clone\\detection}} &\multirow{6}{*}{\makecell{Original\\Full\\PTM}}
 & BERT              & 0.865     & 0.875          & 0.844          & 16603          & 55                  & 2501          & 418          \\
  && CodeBERT        & 0.931     & 0.935          & 0.920          & 17015          & 54                  & 2669          & 481          \\
  && StarEncoder     & 0.915     & 0.920          & 0.902          & 17013          & 55                 & 2622          & 479         \\
  && CodeGPT         & 0.933     & 0.937          & 0.922          & 23575          & 42                 & 3256         & 485         \\
  && PolyCoder       & 0.940     & 0.944          & 0.930          & 14491          & 51                  & 3011          & 525          \\
  && CodeGen         & 0.917     & 0.923          & 0.904          & 42594          & 50                  & 23761          & 1220          \\

  \cmidrule(r){2-10}    
                                  
&ProbeFuse     
& {\makecell{structural-syntactic  (CodeBERT)}}             & 0.943        & 0.947 & 0.934 & 6631 & 159             & 844 & 264 \\
\cmidrule(r){2-10}                                     
 \multirow{7}{*}{\makecell{Technical\\debt\\detection}}&\multirow{6}{*}{\makecell{Original\\Full\\PTM}} 
 & BERT           & 0.828        & 0.843          & 0.816          & 2561          & 375        & 2.08          & 414          \\
  && CodeBERT     & 0.846        & 0.853          & 0.831          & 2875          & 378        & 2.00          & 476          \\
  && StarEncoder  & 0.852        & 0.861          & 0.839          & 2881          & 373        & 2.00          & 474         \\
  && CodeGPT     & 0.817        & 0.833          & 0.805          & 3369          & 398        & 2.40         & 480         \\
  && PolyCoder   & 0.829        & 0.840          & 0.815          & 2971          & 329        & 17.44          & 520          \\
  && CodeGen      & 0.831        & 0.841          & 0.816          & 6611          & 182        & 8.35          & 1210          \\

  \cmidrule(r){2-10}    
                                    
 &ProbeFuse     
& {\makecell{lexical-LC-structural-LC-structural  \\ (BERT)-(CodeBERT)-(CodeGen)}}  & 0.860        & 0.866 & 0.846 &3605 & 675             & 1.79 & 335 \\

    \bottomrule                              
\end{tabular}
\vspace{-0.5cm}
\end{table*}

\section{Experimental validation}\label{sec:experimental_validation}
In this section, we design the next two RQs to verify the effectiveness and efficiency of the ProbeFuse.

\textbf{RQ3: How does ProbeFuse perform in performance and greenness?}

\textbf{Approach:} 
To address this issue, we apply our proposed ProbeFuse method to six different code PTMs and code clone detection and technical debt detection tasks, and compare their performance and greenness with the original full code PTMs. Specifically, we also use F1-Score, AUC-PR, and MCC for performance evaluation, while for greenness, we additionally add two metrics of the throughput during training and the latency during testing. 

\textbf{Results:} Table \ref{tab:rq3} shows the performance and greenness evaluation results obtained on the code clone detection and technical debt detection tasks based on ProbeFuse compared with the original six different full code PTMs to be compared.

\textbf{Observation 4) The proposed efficient modular fusion method ProbeFuse has dominant advantages over the original full PTMs in terms of performance and greenness on the code clone detection and technical debt detection tasks.} In more detail, as shown in Table \ref{tab:rq3}, in the code clone detection task, compared with the original full PTM, the ProbeFuse method has an overwhelming advantage in F1-Score, AUC-PR and MCC values, and is better in all six cases, with the F1-Score, AUC-PR and MCC maximum improvements of up to 9\%, 8\% and 11\%, respectively. Meanwhile, the ProbeFuse method outperforms the original full PTMs across all four greenness evaluation metrics, and also performs better in all six cases. Specifically, in the code clone detection task, the ProbeFuse method requires less than half the GPU memory for training all parameters compared to the original full PTMs, achieving a maximum saving of up to 84\% of GPU memory, while achieving more than three times the training throughput of the original full PTMs. Furthermore, during testing, the ProbeFuse method is faster, with latency reduced by 66\% to 96\%, and the model weight file requires only nearly half the hardware storage resources of the original full PTMs. Similar results can also be found in the technical debt detection task. Compared with the original full PTM, the ProbeFuse method also achieves advantages in six cases, with the F1-Score, AUC-PR and MCC maximum improvements of up to 5\%, 4\%, 5\%, respectively.  Although there is no significant advantage in GPU memory consumption for training all parameters of ProbeFuse, which results from ProbeFuse fusing one module each from BERT, CodeBERT, and CodeGen models along with two three-layer linear connection networks, the training throughput is more than twice that of the original full PTM. Furthermore, the ProbeFuse method also exhibits reduced latency during testing, while still maintaining a significant advantage in hardware storage resources required for the model weight files.

\rqbox{\textbf{Summary.} 
Overall, ProbeFuse can achieve better performance than the original PTMs with higher efficiency and fewer hardware resources in the code clone detection and technical debt detection tasks.}

\begin{table*}[!ht]
  \centering
  \caption{Comparison of the time results (seconds) of six original full PTMs and the proposed ProbeFuse on the code clone detection and technical debt detection tasks, the Sum column represents the total time for the six code PTMs.}
  \label{tab:rq4}
  \begin{tabular}{ccccccccc}
    \toprule
    Task Name               & BERT   & CodeBERT  & StarEncoder & CodeGPT & PolyCoder & CodeGen  & Sum & ProbeFuse\\
    \midrule
   Code clone detection     & 20813  & 24257 & 22798 & 37943  & 29970 &  347813  & 483594  &  104236  \\
   Technical debt detection & 2138   & 2348  & 1092  & 1437   & 1536  &  2464    & 11015  &  1126  \\

  \bottomrule
\end{tabular}
\vspace{-0.5cm}
\end{table*}

\textbf{RQ4: How efficient is ProbeFuse in SE practice?}

\textbf{Approach:} 
In real-world scenarios, when developing new models for SE classification tasks, a key challenge is quickly finding the best-performing code PTM as a start. Practitioners may exhaustively fine-tune all candidate models or select models based on experience, e.g., larger scale. In this context, we calculate the time required to obtain the model checkpoints on code clone detection and technical debt detection tasks to compare efficiency. Specifically, for ProbeFuse, we account for the time spent on GA-based search, lightweight evaluation, and final model training, rather than just the training time for the final combined model. For each of the other candidate models, we calculate the time required to obtain the best model checkpoint on the validation set through task-specific fine-tuning. Note that the training and early-stopping strategies employed throughout this process are identical, ensuring a fair comparison of efficiency.

\textbf{Results:} Table \ref{tab:rq4} shows the comparison of the time results of six original full PTMs and the proposed ProbeFuse.

\textbf{Observation 5) The ProbeFuse demonstrates a significant efficiency advantage compared to finding the best code PTM or choosing the big one based on experience for downstream classification tasks.} As shown in Table \ref{tab:rq4}, in the case of six candidate code PTMs, finding the best-performing code PTMs for the code clone detection task requires full fine-tuning these six candidate PTMs, taking a total of 483594 seconds to find their respective optimal model checkpoints. In contrast, the ProbeFuse only takes 104236 seconds to find the optimal module combination, which is only 22\% of the original time. For the technical debt detection task, fine-tuning six candidate code PTMs to obtain the optimal model checkpoint takes 11015 seconds, while ProbeFuse finds the optimal module combination in just 1126 seconds, which is 10\% of the original time. The efficiency advantage of the ProbeFuse becomes even more pronounced if the number of candidate code PTMs is greater or the PTM size is larger since exhaustively fine-tuning all candidate models may need much more time. In addition, compared to select models based on larger-scale experience, i.e., CodeGen, ProbeFuse finds the optimal module fusion in less than half and one-third of the time required to finetune CodeGen on the two tasks, respectively. Therefore,  ProbeFuse is worth trying in SE practice rather than focusing on choosing one single code PTM or retraining entirely new PTMs. 

\rqbox{\textbf{Summary.} 
ProbeFuse offers a more efficient alternative to exhaustive fine-tuning or empirical selection across multiple code PTMs by substantially reducing the cost of model selection through identifying high-performing modular fusion in SE practice.}

%% file: 07-Discussions.tex
\section{Discussion}\label{sec:discussion}
In this section, we discuss the ProbeFuse methods in depth. Specifically, we first compare ProbeFuse with the best functional module fusion methods to demonstrate its necessity. We then discuss the advantages of its two key components: the probe-guided mechanism and the genetic search algorithm. Next, we compare ProbeFuse with related approaches, including the layer reuse method Coding-Fuse and code PTMs distillation methods. Finally, we discuss potential threats to the validity of our conclusions.

\subsection{ProbeFuse vs best functional modules fusion}
An intuition is that the optimal fusion can be obtained by directly combining the best lexical, syntactic, and structural modules identified through probing. However, our results show that intuition does not hold. 

\textbf{Individually optimal functional modules do not form the best fusion.} As shown in Table \ref{tab:dis1}, on the code clone detection task, the best functional modules fusion achieves an F1-score of 0.924, an AUC-PR of 0.928, and an MCC of 0.912, whereas ProbeFuse further improves these metrics to 0.943, 0.947, and 0.934, respectively. Similar trends are observed on the technical debt detection task, where ProbeFuse improves the F1-score, AUC-PR, and MCC from 0.849, 0.855, and 0.834 to 0.860, 0.866, and 0.846. This phenomenon indicates that probing evaluates modules independently, while downstream performance depends on the interactions among modules. Individually optimal functional modules with code knowledge may already encode information that overlaps substantially with others. Consequently, combining several individually optimal functional modules may introduce representational redundancy rather than complementary knowledge. Therefore, the effectiveness is determined not only by the individual functional modules but also by their complementarity and interaction, like the diversity principle widely observed in ensemble learning. This also explains the necessity of the genetic search strategy in ProbeFuse. While probing identifies modules that contain discriminative lexical, syntactic, or structural knowledge, GA search discovers module combinations that maximize downstream task performance by exploiting complementary and synergistic relationships among modules. Consequently, we recommend that SE researchers and practitioners try using the ProbeFuse framework to fuse functional modules with interaction and diversity to generate new code PTMs, thereby obtaining novel models that could balance performance and greenness with different parameter scales and complementary semantic knowledge. 

\begin{table}[t]
  \centering
  \setlength{\tabcolsep}{1.8pt} 
\caption{Performance comparison results between the ProbeFuse and the best functional modules fusion.}
  \label{tab:dis1}
\begin{tabular}{ccccc}
    \toprule
Tasks & Methods       & F1-Score$\uparrow$            & AUC-PR$\uparrow$        & MCC$\uparrow$                  \\
    \midrule
\multirow{2}{*}{\makecell{Code clone\\detection}} &Best functional modules fusion    & 0.924          & 0.928          & 0.912               \\
&ProbeFuse    & \textbf{0.943}          & \textbf{0.947}          & \textbf{0.934}               \\
\multirow{2}{*}{\makecell{Technical debt\\detection}} &Best functional modules fusion        & 0.849          & 0.855          & 0.834           \\
&ProbeFuse         & \textbf{0.860}          & \textbf{0.866}          & \textbf{0.846}          \\
  \bottomrule
\end{tabular}
\end{table}

\subsection{Advantages of Probe mechanism and GA search}
ProbeFuse consists of two key components: probe-guided modularization, which partitions each code PTM into lexical, syntactic, and structural modules, and GA-based search, which selects and fuses modules from the candidate module pools. A natural question is whether these two components actually contribute to the final performance or whether simpler alternatives would suffice. To answer this question, we conduct a controlled experiment: while keeping the rest of the processing flow unchanged, we replace these two components with their corresponding randomized schemes. Subsequently, we compare the performance of the model obtained from this study on code clone detection and technical debt detection tasks. Specifically, for the probing component, we replace probe-guided modularization with random modularization, which partitions each PTM into four modules along its depth without using any probing signals, and then applies the same GA search to the resulting candidate modules. For the search component, we replace the GA search with random search, which uniformly samples combinations from the search space, evaluates the same number of module combinations as the original GA, and outputs the best combination found. We report the performance of the resulting models to assess the contributions of these two components.

\textbf{Both probe-guided modularization and GA-based search are essential to ProbeFuse.} As shown in Table~\ref{tab:dis2}, on code clone detection, replacing probe-guided modularization with random modularization reduces the F1-score, AUC-PR, and MCC from 0.943, 0.947, and 0.934 to 0.929, 0.931, and 0.924, respectively. Replacing the GA with random search reduces these metrics to 0.932, 0.938, and 0.922, respectively. On technical debt detection, random modularization decreases the three metrics from 0.860, 0.866, and 0.846 to 0.851, 0.857, and 0.836, respectively, while random search reduces them to 0.853, 0.861, and 0.840, respectively. Both randomized variants underperform ProbeFuse on both tasks, and the performance drops caused by the two substitutions are comparable in magnitude. These results indicate that each component makes a substantive contribution to the final performance. And reveal that the two components play distinct but complementary roles. Probe-guided modularization ensures that candidate modules are functionally meaningful and capture discriminative lexical, syntactic, and structural knowledge. Without this component, random partitioning may mix informative and uninformative layers, forcing the subsequent search to spend its budget exploring candidates that are less likely to complement one another. GA-based search exploits interactions among different functional modules. Since in random search, the same evaluation budget is spread across a large number of redundant or incompatible combinations, resulting in the best combination eventually found being consistently inferior to the combination determined by the GA. In other words, probing narrows the search space to modules worth combining, while the GA identifies combinations that maximize knowledge complementarity rather than redundancy. Neither component alone is sufficient; instead, they are complementary rather than interchangeable. Therefore, we recommend that SE researchers and practitioners incorporate both components when reusing code PTMs through modularization, rather than relying on arbitrary layer partitioning or random combination selection.

\begin{table}[t]
  \centering
  \setlength{\tabcolsep}{1.8pt} 
\caption{Performance comparison between ProbeFuse and two random variants.}
  \label{tab:dis2}
\begin{tabular}{ccccc}
    \toprule
Tasks                                     & Metrics & Random+GA & Probe+Random & ProbeFuse \\ 
    \midrule
\multirow{3}{*}{\makecell{Code clone detection}}     & F1-Score$\uparrow$          & 0.929                & 0.932                   & \textbf{0.943}                  \\  
                                          & AUC-PR$\uparrow$            & 0.931                & 0.938                   & \textbf{0.947}                  \\  
                                          & MCC$\uparrow$               & 0.924                & 0.922                   & \textbf{0.934}                  \\  
    \midrule
\multirow{3}{*}{\makecell{Technical debt detection}} & F1-Score$\uparrow$          & 0.851                & 0.853                   & \textbf{0.860}                  \\  
                                          & AUC-PR$\uparrow$            & 0.857                & 0.861                   & \textbf{0.866}                  \\ 
                                          & MCC$\uparrow$              & 0.836                & 0.840                   & \textbf{0.846}                  \\  
                                            \bottomrule

\end{tabular}
\end{table}

\begin{table*}[t]
\centering
\caption{Qualitative conceptual comparison between ProbeFuse and Coding-Fuse.}
\label{tab:concept}
\begin{tabular}{p{3.2cm}p{6.6cm}p{6.6cm}}
\toprule
Dimension & Coding-Fuse & ProbeFuse \\
\midrule
Layer selection & Performance-oriented: the single layer with the maximum evidence value, together with its preceding layers & Knowledge-oriented: probe-guided partition layers into lexical, syntactic, and structural modules \\
Fusion scope & Exactly two complete sub-models with output-level soft voting & Multiple functional modules across architectures with adjustable depth and trainable connectors \\
Fusion selection & Enumerates candidate pairwise combinations and manually selects the best & GA searches the module space and directly returns the elitist model \\
\bottomrule
\end{tabular}
\end{table*}

\subsection{ProbeFuse vs Coding-Fuse}
In recent years, SE researchers have proposed approaches that construct fused models by reusing internal layers of code PTMs, rather than selecting a single PTM. Among these approaches, the most recent work closely related to ours is Coding-Fuse \cite{DBLP:conf/kbse/ZhaoGHJW25}. We therefore briefly discuss the differences between the two approaches. It is worth noting that ProbeFuse and Coding-Fuse target different objectives. Accordingly, we conduct a qualitative, conceptual comparison and summarize their differences in Table~\ref{tab:concept}, which we briefly explain below.

\textbf{ProbeFuse and Coding-Fuse are not mutually exclusive alternatives, but rather designed for different application scenarios.} As shown in Table~\ref{tab:concept}. Firstly, ProbeFuse partitions code PTMs in a knowledge-oriented manner, whereas Coding-Fuse selects layers individually based on their task-specific performance. Consequently, Coding-Fuse focuses on identifying the individually best-performing layers, while ProbeFuse combines probe-guided modularization with GA-based search to exploit complementarity among modules. Moreover, under the same hardware constraints, Coding-Fuse can leverage only a limited number of models, whereas ProbeFuse can incorporate functional modules from a more diverse set of models. This limitation arises because Coding-Fuse requires retaining all preceding layers up to the selected best-performing layer, which restricts its ability to integrate layers from a larger number of models. Secondly, ProbeFuse supports cross-architecture fusion with multiple modules and adjustable model depth, whereas Coding-Fuse fuses only two complete submodels. Therefore, ProbeFuse offers greater expressive flexibility when the candidate PTM pool contains diverse architectures and the optimal combination may not correspond to two complete models. Conversely, Coding-Fuse provides a more straightforward workflow when the task is well defined, the candidate model pool is small, and pairwise fusion is sufficient. Finally, ProbeFuse produces the best-performing model through an end-to-end optimization process, whereas Coding-Fuse still requires manual enumeration and selection, i.e., the best solution must be manually selected from multiple candidate fusion schemes. In practice, this means that users do not know in advance which combination will perform best and must first train the candidate combinations before making a selection. In contrast, ProbeFuse uses validation F1-score as its fitness function and directly returns the elite chromosome identified by the GA, yielding the final model through a single search process. Thus, ProbeFuse's efficiency is end-to-end, encompassing the entire selection process from the candidate module pool to the final model. This advantage becomes increasingly significant as the number of candidate PTMs grows or the models become larger. Therefore, we recommend that SE researchers and practitioners consider ProbeFuse when working with a large and architecturally diverse candidate PTM pool and seeking to construct fused models automatically. ProbeFuse can exploit the complementary strengths of multiple code PTMs to produce new models that balance predictive performance and computational efficiency without requiring pre-training from scratch. In contrast, Coding-Fuse remains a more straightforward choice when fusion is restricted to two code PTMs and the candidate combinations can be evaluated individually.

\subsection{ProbeFuse vs distillation}
Recently, SE researchers have proposed several methods \cite{DBLP:conf/icse/Shi0KXH024, DBLP:conf/kbse/Shi0XK022} to optimize code PTMs using task-specific knowledge distillation, which are common methods for reusing code PTMs and demonstrating good performance on downstream classification tasks in SE. Therefore, we briefly discuss the differences between these methods and the ProbeFuse proposed in this paper. Specifically, we compare ProbeFuse with Compressor, Avatar, and Morph on three performance metrics (F1-Score, AUC-PR, MCC) and two hardware resource metrics (GPU, Storage) on the code clone detection task. These three methods all use CodeBERT as a benchmark PTM for knowledge distillation to obtain distilled models and all perform well on the clone detection task. Since these three distilled methods use the same valid and test dataset and are different from ours, for convenience and to maintain the best performance of their methods, we test ProbeFuse on the same clone detection task test set as theirs and compare with them. Specifically, we reuse the RQ3 ProbeFuse checkpoint and only evaluate it on the same distillation test set of these works. That set is a 4,000-example subset of our Table \ref{tab:dataset} test set, which means that none of these examples were used in our GA search, validation, or fine-tuning, and the evaluation of ProbeFuse is not compromised by data leakage, thereby ensuring the rigor of the methodological comparison.

\begin{table}[t]
  \centering
  \setlength{\tabcolsep}{4.6pt} 
\caption{Comparison results between the ProbeFuse and SE distillation methods on the code clone detection.}
  \label{tab:dis3}
\begin{tabular}{cccccc}
    \toprule
Methods       & F1-Score$\uparrow$            & AUC-PR$\uparrow$        & MCC$\uparrow$           & GPU$\downarrow$        & Storage$\downarrow$             \\
    \midrule
CodeBERT      & 0.967          & 0.981          & 0.936          & 17008 MB          & 481.7 MB          \\
Compressor    & 0.944          & 0.961          & 0.889          & 6383 MB           & \textbf{3.2 MB}        \\
Avatar        & 0.927          & 0.949          & 0.857          & \textbf{3177 MB}  & 5.4 MB \\
Morph         & 0.871          & 0.907          & 0.747          & \textbf{3177 MB}  & 5.4 MB \\
ProbeFuse & \textbf{0.973} & \textbf{0.982} & \textbf{0.947} & 6631 MB           &  263.7 MB  \\
  \bottomrule
\end{tabular}
\end{table}

\textbf{ProbeFuse and distillation methods represent complementary approaches with different performance–greenness trade-offs.} As shown in Table \ref{tab:dis3}, ProbeFuse surpasses their best checkpoints on the same test set, exceeding the latest tool Morph by 11.7\%, 8.3\%, and 26.8\% in F1-Score, AUC-PR, and MCC, respectively. ProbeFuse also outperforms the earlier distillation model methods Compressor and Avatar across all three performance metrics. However, ProbeFuse lags behind the three distillation methods in terms of hardware resources. The distilled models obtained from Avatar and Morph require only 5.4 MB of Storage, and the GPU memory required for training the model is half that of ProbeFuse. And the GPU memory required for training the distilled model from Compressor is similar to that of ProbeFuse, but the Storage required is only 3.2 MB. This difference indicates that the main goal of these distillation model methods is to reduce the size of the code PTM, accepting a performance drop. While our proposed ProbeFuse aims to improve the performance limits of existing code PTMs and task performance while reducing size through the modular fusion of different code PTMs. Consequently, ProbeFuse achieves higher performance but requires larger storage and training memory than the distilled models. The results shown in Table \ref{tab:dis3} also prove this point, the distilled models obtained from these three CodeBERT-based distillation methods are inferior to CodeBERT in all three performance metrics, while ProbeFuse comprehensively surpasses CodeBERT and requires only half the GPU and Storage. Therefore, we recommend that SE researchers and practitioners try using our proposed ProbeFuse framework to generate new code PTMs that can break through the performance limits of existing code PTMs, and then apply knowledge distillation on this basis to obtain a smaller distillation model.

\subsection{Threats to validity}\label{sec:threats_to_validity}
Although the experiments in this study demonstrate the effectiveness of our method, the broader validity of these findings may still be subject to certain limitations.

Most of threats come from external validity. In our preliminary study, we just conducted a small-scale experiment to evaluate the code module fusion strategy, which may limit the generalizability of the results. However, we believe that the conclusions of the large-scale experiments may still be consistent with existing findings, as existing results have demonstrated the feasibility of code modularization integration. For the proposed method, ProbeFuse, we only evaluated it on two SE classification tasks and six code PTMs, which may limit the validity of ProbeFuse. However, we have focused on the most widely concerned code clone detection and technical debt detection tasks in the SE field, which have a dataset of over one million examples, and tried to use six code PTMs to cover encoder and decoder architectures to mitigate this threat. However, the model scales selected are still limited due to hardware limitations, and encoder-only and decoder-only architectures models are insufficient to cover the excluded encoder–decoder architectures models, and the two SE tasks are both based on Java and technical debt detection particularly relies heavily on natural-language comments. Therefore, it is still necessary to extend the experiments to more code PTMs and SE classification tasks with different programming languages to promote the generalizability of the conclusions. The biggest threats to internal validity are the evaluation, while we counteract this threat by evaluating performance with F1-Score, AUC-PR, MCC and greenness by monitoring efficiency and resource with throughput and GPU memory occupied during training and the latency time during test and the final storage size. A possible threat to construct validity is the code module fusion method. To demonstrate the universality of the method, we used a simple three-layer linear fully connected layer and a three-layer linear network with a gating mechanism as candidate fusion connection layers for ProbeFuse. This means that these two may not fully leverage the advantages of different code modules. Nevertheless, ProbeFuse still achieved significant advantages in this case, which is enough to illustrate its great potential. Another interesting phenomenon is that manual fusion of StarEncoder-CodeGPT outperforms ProbeFuse on the clone detection task. ProbeFuse doesn't find the optimal fusion, which is normal because the designed GA aims to find the relatively optimal value within the solution space, such manual combinations not found yet within limited time. However, future efforts should use more advanced modular fusion methods or solution algorithms to fully realize its advantages.

%% file: 08-Conclusion.tex
\section{Conclusion}\label{sec:conclusions}
In this paper, we first conduct a preliminary study and found that code PTMs can outperform their full model by retaining only code attribute information, while fusing functional modules from different code PTMs has the potential to combine the advantages of different PTMs to improve the performance of classification tasks while reducing hardware resource consumption. But we also found that different module combinations lead to different performance levels. Therefore, we propose ProbeFuse, which first uses probing technology to detect code PTMS to construct candidate module sets and then uses GA to search and fuse the most beneficial complementary code functional modules from the candidate module sets to form a new PTM. Large-scale experiments on six code PTMs and two classification tasks with multiple evaluation metrics show that the ProbeFuse has great advantages in performance, greenness and efficiency. ProbeFuse provides clues for future SE researchers and practitioners to reuse code PTMs for intelligent modular model development and deployment to achieve performance, efficiency, and resource improvements.